\PassOptionsToPackage{unicode}{hyperref}
\PassOptionsToPackage{hyphens}{url}
\documentclass[12pt]{article}

\usepackage{amsmath,amssymb,amsthm}
\usepackage[T1]{fontenc}
\usepackage[utf8]{inputenc}
\usepackage{lmodern}
\usepackage{microtype}
\usepackage{xcolor}
\usepackage{booktabs,array}
\usepackage{enumitem}
\usepackage{natbib}
\usepackage{hyperref}
\usepackage{bookmark}
\usepackage{graphicx}

\hypersetup{
  pdftitle={From Marginal Counts to Population Size: A Chicken--Egg Gibbs Sampler for the Binomial N Problem},
  pdfauthor={Jung In Kim and Hyungsuk Tak},
  pdfkeywords={data augmentation, hypergeometric distribution, population abundance, Poisson thinning, replicated counts},
  colorlinks=true,
  linkcolor=blue,
  citecolor=blue,
  urlcolor=blue
}

\newtheorem{proposition}{Proposition}
\newcommand{\Pois}{\operatorname{Poisson}}
\newcommand{\Bin}{\operatorname{Binomial}}
\newcommand{\Beta}{\operatorname{Beta}}
\newcommand{\Gam}{\operatorname{Gamma}}
\newcommand{\Hyper}{\operatorname{Hypergeometric}}

\newcommand{\anon}{1}
\begin{document}

\def\spacingset#1{\renewcommand{\baselinestretch}{#1}\small\normalsize}
\spacingset{1}

\if1\anon
{
  \title{\bf From Marginal Counts to Population Size:\\
  A Chicken--Egg Gibbs Sampler for the Binomial $N$ Problem}

\author{
Jung In Kim\\
Department of Statistics, Pennsylvania State University
\and
Hyungsuk Tak\\
Department of Statistics, Pennsylvania State University\\
Department of Astronomy and Astrophysics, Pennsylvania State University\\
Institute for Computational and Data Sciences, Pennsylvania State University\\
The Research Institute of Basic Sciences, Seoul National University
}
  \maketitle
}
\fi

\if0\anon
{
  \bigskip\bigskip\bigskip
  \begin{center}
  {\LARGE\bf From Marginal Counts to Population Size:\\
  A Chicken--Egg Gibbs Sampler for the Binomial $N$ Problem}
  \end{center}
  \medskip
}
\fi

\bigskip
\begin{abstract}
Replicated binomial counts with an unknown common size arise when a fixed population is observed repeatedly but individual identities are unavailable. The conditional distribution of the population size is then nonstandard and has unbounded support. We introduce a data augmentation scheme that replaces this update with draws from standard distributions. Conceptually, the observed count on each occasion is the size of an unobserved set of detected individuals. Conditional on the current population size, the size of the union of these sets is generated sequentially using hypergeometric draws. Poisson splitting then implies that the number of individuals never detected is conditionally Poisson. With beta and gamma priors, all remaining updates are conjugate. We prove that the resulting algorithm is an exact Gibbs sampler for the intended posterior. The construction avoids both enumeration of latent capture histories and numerical truncation of the population size. It also extends directly to occasion-specific detection probabilities. In two examples using animal-count data, the proposed sampler achieves 1.5–3.5 times as many effective samples per CPU second as the competing direct conditional and discrete slice samplers. It also achieves the largest effective sample size under equal CPU-time budgets, even after thinning to match chain lengths.
\end{abstract}

\vfill

\newpage
\spacingset{1.8} % Required by the journal template.

\section{Introduction}\label{sec:introduction}

Suppose that $k$ counts are collected from the same closed population,
\begin{equation}
  Y_j\mid N,\theta \stackrel{\mathrm{ind}}{\sim}
  \Bin(N,\theta), \qquad j=1,\ldots,k,
  \label{eq:model-y}
\end{equation}
where both the common population size $N$ and detection probability $\theta$
are unknown. This is the classical binomial $N$ problem with replicated
observations. Early work emphasized estimation of $N$ and the instability
caused by jointly estimating $N$ and $\theta$
\citep{olkin1981,carroll1985}.
\citet{raftery1988} developed an influential hierarchical Bayesian solution by
assigning a Poisson distribution to $N$. His construction gives a flexible
prior and a coherent posterior analysis, but the resulting full conditional
distribution of $N$ is nonstandard and has unbounded support.

The same hierarchy later became widely known as the Poisson $N$-mixture model
for replicated counts of unmarked populations \citep{royle2004}.
Likelihood implementations commonly evaluate an infinite sum by truncating
it at a chosen upper bound. \citet{dennis2015} showed that an inadequate
bound can distort inference and used an equivalent multivariate Poisson
representation to avoid such truncation in likelihood-based inference.
Here, we exploit the same representation to construct a truncation-free
Gibbs update for $N$. General Bayesian software can instead retain each
latent population size and apply a discrete Metropolis or other generic
update, but this does not exploit the special probabilistic structure of
the model \citep{turek2020}.

Our starting point is the elementary ``chicken and egg'' representation of
Poisson thinning \citep{blitzstein2019}. If a chicken lays a Poisson number
of eggs and each egg hatches independently, then the numbers of hatched
and unhatched eggs are independent Poisson variables. This relationship is
a standard consequence of Poisson splitting and is often used pedagogically.
With only one binomial count, the number of detected individuals is known,
and augmenting the data by the number of undetected individuals immediately
produces a simple Gibbs sampler. With replicated counts, however, some
individuals may be detected on multiple occasions. Because individual
identities are unavailable, the total number of distinct individuals
detected at least once is unknown.

We resolve this difficulty by interpreting each marginal count as the size
of a latent detection set. Sequential hypergeometric draws generate the number
of distinct individuals detected at least once, without assigning labels to
individuals or instantiating the full table of $2^k-1$ nonzero capture
histories. Once this union size is available, Poisson splitting again gives a
standard update for the never-detected count. The resulting procedure is an
ordinary data-augmentation Gibbs sampler whose updates use only
hypergeometric, Poisson, beta, and gamma random variables.

Several components of the proposed approach are well established.
Data augmentation is classical \citep{tanner1987}; Gibbs sampling for
capture--recapture was developed by \citet{george1992}; Bayesian multivariate
Poisson augmentation goes back at least to \citet{tsionas1999}; and the
capture-history representation of the Poisson $N$-mixture model is explicit
in \citet{dennis2015}. General methods also exist for latent contingency
tables observed through margins or other linear summaries
\citep{dobra2006,link2010,zhang2019}.
The key observation here is that, conditional on $N$ and the observed count
on each occasion, all subsets of individuals of that size are equally
likely. This property allows us to generate the total number of distinct
detected individuals directly from the marginal counts, without
reconstructing individual capture histories. To our knowledge, this
specific construction has not previously been described.

We illustrate the computational advantages of the proposed sampler using
the impala and waterbuck data sets analyzed by \citet{raftery1988}.
We compare the proposed sampler with direct full conditional sampling
and discrete slice sampling under two computational settings: a fixed
number of iterations and a fixed CPU-time budget. In both examples,
the proposed sampler achieves greater effective sample sizes per unit
of CPU time than the competing samplers.

\section{The proposed data augmentation}
\label{sec:proposed_augmentation}

The key idea of the proposed augmentation is to decompose the unknown population size into two latent counts: the number of distinct individuals detected at least once and the number never detected. We first introduce the hierarchical model and then show how these two counts can be generated using hypergeometric draws and Poisson splitting, respectively.

\subsection{The hierarchical binomial \texorpdfstring{$N$}{N} model}
\label{sec:model}

We use the parameterization
\begin{equation}
  N\mid\mu\sim\Pois(\mu),\qquad
  \mu\sim\Gam(\alpha,\beta),\qquad
  \theta\sim\Beta(a,b),
  \label{eq:priors}
\end{equation}
where the gamma distribution has shape $\alpha$ and rate $\beta$. The priors
on $\mu$ and $\theta$ are independent. This includes a proper version of
Raftery's hierarchy \citep{raftery1988}. In Raftery's notation,
$\lambda=\mu\theta$ and
$N\mid\lambda,\theta\sim\Pois(\lambda/\theta)$. His limiting prior
$\pi(\lambda,\theta)\propto1/\lambda$ transforms to
$\pi(\mu,\theta)\propto1/\mu$, corresponding formally to
$\alpha=\beta=0$ and $a=b=1$ in Eq.~\eqref{eq:priors}. Proper priors are
convenient for the general development; the limiting prior may be used
when at least one count is positive and posterior propriety is verified.

Let $\boldsymbol y=(y_1,\ldots,y_k)$,
$S=\sum_{j=1}^k y_j$, and $y_{\max}=\max_j y_j$. Directly from
\eqref{eq:model-y}--\eqref{eq:priors},
\begin{align}
 \Pr(N=n\mid\mu,\theta,\boldsymbol y)
 &\propto
 \frac{\mu^n}{n!}
 \left\{\prod_{j=1}^k \binom{n}{y_j}\right\}
 (1-\theta)^{kn-S}\,\mathbf 1(n\ge y_{\max}).
 \label{eq:direct-N}
\end{align}
The factor $\theta^S e^{-\mu}$ does not depend on $n$ and has been omitted.
The distribution in Eq.~\eqref{eq:direct-N} does not belong to a standard
distribution family, and its support has no finite upper endpoint.
This is the only nonstandard full conditional distribution in an
otherwise conjugate Gibbs sampler.

Rather than sampling directly from Eq.~\eqref{eq:direct-N}, we introduce
a latent variable representing the number of distinct individuals
detected at least once. As shown below, introducing this variable
allows us to update the population size using standard distributions.

\subsection{Sequential generation of the union size}
\label{sec:augmentation}

Temporarily label the $N$ individuals by $1,\ldots,N$.
Augment the model by introducing independent Bernoulli detection
indicators for each individual on each occasion, conditional on
$(N,\theta)$. This construction recovers the marginal binomial
model in Eq.~\eqref{eq:model-y}.  For occasion $j$,
define the latent set
\begin{equation}
  A_j=\{i:\text{individual $i$ is detected on occasion $j$}\}.
\end{equation}
Only its cardinality is observed: $Y_j=|A_j|$. Conditional on $N$ and
$Y_j=y_j$, $A_j$ is a uniformly selected $y_j$-element subset of
$\{1,\ldots,N\}$. The sets are conditionally independent across occasions.

Let
\begin{equation}
  U_j=\left|\bigcup_{\ell=1}^j A_\ell\right|,
  \qquad U=U_k,
\end{equation}
so that $U$ is the number of distinct individuals detected at least once.
We never need to generate the labels in the sets. Set $U_1=y_1$ and, for
$j=2,\ldots,k$, define
\begin{equation}
  R_j=\left|A_j\cap\left(\bigcup_{\ell<j}A_\ell\right)\right|.
\end{equation}
Given $U_{j-1}$, the population contains $U_{j-1}$ previously detected and
$N-U_{j-1}$ not-yet-detected individuals. Hence
\begin{equation}
  R_j\mid U_{j-1},N,y_j
  \sim \Hyper(N,U_{j-1},y_j),
  \label{eq:hyper}
\end{equation}
where the arguments denote the population size, the number of previously
detected individuals, and the sample size, respectively. Its probability
mass function is
\begin{equation}
  \Pr(R_j=r\mid U_{j-1},N,y_j)
  =
  \frac{
    \binom{U_{j-1}}{r}
    \binom{N-U_{j-1}}{y_j-r}
  }{
    \binom{N}{y_j}
  },
  \label{eq:hyper-pmf}
\end{equation}
for integers $r$ satisfying
\[
  \max\{0,y_j-(N-U_{j-1})\}
  \leq r \leq
  \min\{U_{j-1},y_j\}.
\]
The union size then evolves deterministically as
\begin{equation}
  U_j=U_{j-1}+y_j-R_j.
  \label{eq:union}
\end{equation}

Although the sets $A_j$ motivate the construction, the Markov chain stores
only the path $(U_1,\ldots,U_k)$, or merely its final value after completing
the sequential draw. The word ``marginal'' in the title refers to the fact
that the observed $y_j$ are margins of the latent capture-history table.

\subsection{The never-detected count}

Once the number of distinct detected individuals $U$ is available,
we can exploit Poisson splitting to generate the number of individuals
never detected.

For each binary history $h=(h_1,\ldots,h_k)\in\{0,1\}^k$, let $X_h$ be the
number of individuals having detection history $h$. Conditional on
$(\mu,\theta)$, Poisson splitting gives mutually independent variables
\begin{equation}
  X_h\sim\Pois\!\left\{
    \mu\theta^{|h|}(1-\theta)^{k-|h|}
  \right\}.
  \label{eq:splitting}
\end{equation}
This is the multivariate Poisson representation studied by
\citet{dennis2015}. The all-zero cell is the number never detected,
\begin{equation}
  X_{\boldsymbol 0}=N-U
  \sim\Pois\{\mu(1-\theta)^k\}.
  \label{eq:zero}
\end{equation}
Because the history cells in~\eqref{eq:splitting} are independent,
$X_{\boldsymbol0}$ is independent of the nonzero cells and therefore of
their margins $\boldsymbol y$ and their total $U$. Consequently,
\begin{equation}
  N\mid U,\mu,\theta,\boldsymbol y
  \overset{d}{=}U+\Pois\{\mu(1-\theta)^k\}.
  \label{eq:N-update}
\end{equation}

Thus, the nonstandard update for $N$ in Eq.~\eqref{eq:direct-N}
can be replaced by sequential hypergeometric draws to generate $U$,
followed by a Poisson draw to generate the number of never-detected
individuals. This construction forms the basis of the Gibbs sampler
presented in Section~\ref{sec:gibbs}.

\section{The chicken--egg Gibbs sampler}\label{sec:gibbs}

Combining the preceding results gives the following sweep.  At iteration $t$,
using the current $N^{(t-1)}$:
\begin{enumerate}[leftmargin=2.1em,label=\arabic*.]
\item Set $U_1=y_1$.  For $j=2,\ldots,k$, draw
  \[
  R_j\sim\Hyper\{N^{(t-1)},~ U_{j-1},~ y_j\},\qquad
  U_j=U_{j-1}+y_j-R_j.
  \]
\item Draw
  \[
  X_{\boldsymbol0}^{(t)}\sim
  \Pois\{\mu^{(t-1)}(1-\theta^{(t-1)})^k\},
  \qquad N^{(t)}=U_k+X_{\boldsymbol0}^{(t)}.
  \]
\item Draw
  \begin{equation}
  \theta^{(t)}\sim
  \Beta\{a+S,~ b+kN^{(t)}-S\}.                             \label{eq:theta-update}
  \end{equation}
\item Draw
  \begin{equation}
  \mu^{(t)}\sim
  \Gam\{\alpha+N^{(t)},~ \beta+1\}.                       \label{eq:mu-update}
  \end{equation}
\end{enumerate}
The order of the visits is immaterial to the target distribution, although it
may be computationally convenient to begin with the largest observed count.
Doing so can reduce the number of later union increments but is not required
for validity.

\begin{proposition}\label{prop:validity}
The transition in Steps 1--4 is a Gibbs transition for an augmented posterior
whose marginal distribution for $(N,\mu,\theta)$ is the posterior defined by Eq.~\eqref{eq:model-y} and Eq.~\eqref{eq:priors}.
\end{proposition}

\begin{proof}
Augment the model by the latent detection sets $A_1,\ldots,A_k$, and then map
them to their union-size path.  Conditional on $(N,\boldsymbol y)$, every
compatible $A_j$ is uniform over subsets of size $y_j$, independently across
$j$.  Sequential conditioning therefore yields Eq.~\eqref{eq:hyper} and
Eq.~\eqref{eq:union}, proving that Step 1 samples the full conditional of the
union-size path.

Alternatively classify every Poisson individual by its complete binary
detection history.  The splitting theorem gives Eq.~\eqref{eq:splitting}, so the
all-zero cell is independent of all nonzero history cells and,
hence, of the union-size path $(U_1,\ldots,U_k)$.
Step 2 therefore samples the full conditional distribution
of $N$ given this path through its final value $U=U_k$,
as specified in Eq.~\eqref{eq:N-update}.  The augmentation distribution conditional on
$(N,\boldsymbol y)$ contains neither $\mu$ nor $\theta$.  Thus their full
conditionals are unchanged from the original hierarchy and are precisely
Eq.~\eqref{eq:theta-update} and Eq.~\eqref{eq:mu-update}.  Each step is consequently a
full-conditional update under the same augmented posterior.  Marginalizing
the detection sets recovers the original binomial likelihood, which proves
the claim.
\end{proof}

Under nondegenerate proper priors, the induced chain for $N$
is irreducible and aperiodic on
$\{y_{\max},y_{\max}+1,\ldots\}$.
For any current $N$, there is positive probability that all
detection sets are contained in a common set of size $y_{\max}$,
so that $U=y_{\max}$. The subsequent Poisson draw assigns
positive probability to every nonnegative integer.
Consequently, the chain can reach any feasible population size
in one sweep, including its current state.

The distinction between observed identities and observed marginal counts is
central.  In ordinary capture--recapture data, the number $r$ of distinct
individuals captured at least once is observed.  Under a Poisson abundance
model, \citet{george1992} obtain a simple update for the unseen population
conditional on $r$ and the capture probabilities.  In the present problem,
only $(y_1,\ldots,y_k)$ are observed, so $r=U$ is itself missing.  Step 1 may be
viewed as supplying exactly this missing quantity, after which Step 2 becomes
the corresponding Poisson-thinning update.

The multivariate Poisson literature also introduces independent latent
components to simplify a difficult joint mass function.  \citet{tsionas1999}
developed a Bayesian data-augmentation analysis for the common-shock model,
and \citet{karlis2005} considered richer pairwise covariance structures.  A
fully general $k$-variate reduction can require $2^k-1$ components
\citep{inouye2017}.  The $N$-mixture rates in Eq.~\eqref{eq:splitting} have the
special product form imposed by independent detection.  Given the observed margins, the beta and gamma updates depend
on the latent histories only through $N$. For the update of $N$,
the nonzero history cells need to be summarized only by their
total $U$, because the all-zero cell is independent of them.
This makes the scalar union size $U$ sufficient for the
augmentation used here.

Observed margins of latent tables arise more generally in disclosure
limitation, misclassification, and capture--recapture.  Existing algorithms
may update many cells through local or global Metropolis moves
\citep{dobra2006}, exploit a null-space basis \citep{link2010}, or approximate
the latent-count likelihood \citep{zhang2019,zhang2023}.  Those general
approaches accommodate structures for which no scalar reduction is available.
The present sampler instead exploits the exchangeability of individuals and
the common binomial detection model.

\section{Numerical examples}\label{sec:numerical_examples}

We investigate the computational performance of the proposed sampler
using two data sets analyzed by \citet{raftery1988}. The first data set
consists of five counts of impala herds, $(15,20,21,23,26)$, and the
second consists of five counts of waterbuck, $(53,57,66,67,72)$.
Both data sets represent repeated observations of a population whose
size and detection probability are unknown.

\subsection{Computational settings}

We compare the proposed sampler with two alternative schemes for
updating $N$ in Eq.~\eqref{eq:direct-N}: direct full conditional
sampling \citep[Chapter~3]{devroye1986} and a discrete version
of slice sampling \citep{neal2003}. The direct sampler evaluates
and normalizes the conditional probability mass function over an
adaptively determined finite range of integers. We use a numerical
tolerance of $10^{-12}$ to control the omitted conditional probability
mass. The discrete slice sampler exploits the log-concavity of
the conditional probability mass function in Eq.~\eqref{eq:direct-N}
to identify a contiguous interval of integers from which $N$ is
sampled uniformly.

All sampling schemes are implemented in R (version 4.6.1).
All chains are run sequentially on a Mac equipped with a
2.40~GHz Intel Core i5-8279U processor.
CPU time includes initialization, burn-in, and sampling,
but excludes posterior diagnostics and plotting.

Table~\ref{tab:algorithm_comparison} summarizes the computational
characteristics of the three sampling schemes. Unlike direct
conditional sampling, the proposed scheme does not require numerical
truncation or normalization. Unlike discrete slice sampling, it does
not require repeated evaluations of the unnormalized probability
mass function or numerical searches for slice boundaries. Instead,
it updates $N$ using $k-1$ hypergeometric draws and one Poisson draw.

\begin{table}[b!]
\centering
\footnotesize
\setlength{\tabcolsep}{2.5pt}
\caption{Computational characteristics of the three sampling
schemes for updating $N$.}
\label{tab:algorithm_comparison}
\begin{tabular}{@{}p{0.32\columnwidth}ccc@{}}
\toprule
Requirement
& \shortstack{Chicken--\\egg}
& \shortstack{Direct\\conditional}
& \shortstack{Discrete\\slice} \\
\midrule
Truncation-free
& Yes & No & Yes \\
Tolerance-free
& Yes & No & Yes \\
Tuning-free $N$ update
& Yes & No$^*$ & Yes \\
No conditional PMF evaluations
& Yes & No & No \\
No boundary search
& Yes & No & No \\
No numerical normalization
& Yes & No & Yes \\
Distributional draws per $N$ update
& $k$ & 1 & 2 \\
\bottomrule
\end{tabular}

\smallskip
\begin{minipage}{\columnwidth}
\footnotesize
$^*$The direct sampler requires a numerical tolerance rather
than a conventional MCMC tuning parameter.
\end{minipage}
\end{table}

For each data set, we use $\alpha=\beta=0.001$ and $a=b=1$ in
Eq.~\eqref{eq:priors}, representing a proper approximation to
Raftery's limiting prior specification. The three sampling schemes
share the same hierarchical model, prior specification, and full
conditional updates for $\theta$ and $\mu$; they differ only in
the update for $N$.

We consider two experimental settings. In the first, we run four
chains for each sampling scheme, each with one million retained
iterations following 100,000 burn-in iterations. In the second,
we allocate a fixed computational budget of 120 seconds of CPU time
to each sampling scheme, including burn-in across the four chains.
In both settings, the initial values of $N$ for the four chains are
$y_{\max}$, $2y_{\max}$, $5y_{\max}$, and $10y_{\max}$.

We use the rank-normalized bulk effective sample size (ESS) and
$\widehat R$ of \citet{vehtari2021}, as implemented in the
\texttt{posterior} package, focusing on the population size $N$.
The first experiment compares computational cost and mixing
efficiency given the same number of iterations. The second compares
sampling efficiency given the same computational budget.
We additionally thin the chains in the second experiment to match
the number of retained iterations generated by the slowest sampler
for each data set, allowing a comparison under approximately equal
computational budgets and identical retained chain lengths.

\subsection{Results}

Table~\ref{tab:computational_comparison} summarizes the results for
both data sets. All $\widehat R$ values are below 1.003.

\begin{table*}[t!]
\centering
\small
\setlength{\tabcolsep}{3.5pt}
\caption{Computational comparison of the three sampling schemes
using the impala and waterbuck data. Panel (a) compares the
samplers given one million retained iterations per chain,
whereas panel (b) compares them given 120 seconds of CPU time.
CPU time is summed across four chains, each with 100,000
burn-in iterations. All ESS values denote the bulk effective
sample size of the population size $N$, computed across the
four chains. Iterations in panel (b) denote the number of
retained iterations per chain.}
\label{tab:computational_comparison}

\begin{tabular}{@{}llrrr@{\hspace{1em}}rrrr@{}}
\toprule
& & \multicolumn{3}{c}{(a) Fixed iterations}
  & \multicolumn{4}{c}{(b) Fixed CPU time} \\
\cmidrule(lr){3-5}
\cmidrule(lr){6-9}
Data & Sampler
& CPU (s) & ESS & ESS/s
& CPU (s) & Iterations & ESS (all) & ESS (thin) \\
\midrule
Impala
& Chicken--egg
& 55.23 & 5,580 & \textbf{101.04}
& 120.00 & 2,298,149 & \textbf{13,853} & \textbf{13,855} \\
& Direct
& 277.77 & 9,453 & 34.03
& 120.00 & 372,759 & 4,119 & 4,119 \\
& Slice
& 141.94 & 9,659 & 68.05
& 120.00 & 728,535 & 7,524 & 7,526 \\
\addlinespace
Waterbuck
& Chicken--egg
& 55.64 & 3,250 & \textbf{58.41}
& 120.00 & 1,639,236 & \textbf{4,831} & \textbf{4,830} \\
& Direct
& 346.09 & 5,777 & 16.69
& 120.00 & 286,978 & 1,872 & 1,872 \\
& Slice
& 161.58 & 5,450 & 33.73
& 120.01 & 711,318 & 4,018 & 4,016 \\
\bottomrule
\end{tabular}
\end{table*}

In the fixed-iteration experiment, the proposed sampler yields smaller
effective sample sizes than the competing samplers, consistent with
the additional dependence introduced by data augmentation.
However, its substantially lower computational cost per iteration
more than compensates for this reduction in mixing efficiency.
For the two data sets, the proposed sampler achieves approximately
3.0--3.5 times the ESS per CPU second of direct conditional sampling
and 1.5--1.7 times that of discrete slice sampling.

The fixed-CPU-time experiment leads to the same conclusion.
The proposed sampler generates more iterations and achieves a larger
ESS than either competing sampler within the same computational
budget. After thinning, each sampler retains 372,759 iterations per
chain for the impala data and 286,978 iterations per chain for the
waterbuck data. Thinning has negligible impact on the estimated ESS,
and the proposed sampler remains the most efficient in both examples.

\begin{figure*}[t!]
\centering
\includegraphics[width=\textwidth]{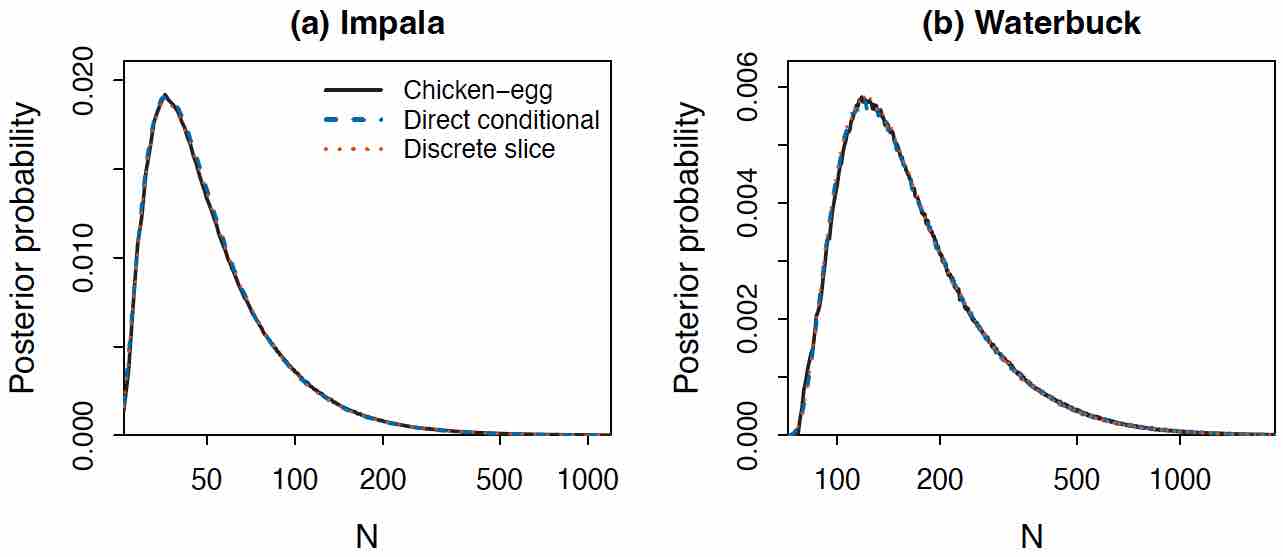}
\caption{Empirical marginal posterior probability mass functions
of the population size $N$ obtained by the three sampling schemes
for (a) the impala and (b) the waterbuck data in the
fixed-iteration experiment. Each curve is based on four chains
with one million retained iterations per chain.
The horizontal axes are on a logarithmic scale.}
\label{fig:posterior_comparison}
\end{figure*}

Figure~\ref{fig:posterior_comparison} compares the empirical
marginal posterior probability mass functions of $N$ obtained
by the three sampling schemes in the fixed-iteration experiment.
The three curves are nearly indistinguishable for both data sets,
indicating close agreement in posterior inference despite
substantial differences in computational cost.
These examples illustrate that the probabilistic simplicity
of the proposed sampler can translate into substantial
improvements in computational efficiency.

\section{Discussion}\label{sec:discussion}

The replicated binomial $N$ problem is easy to state but involves
a nonstandard discrete full conditional distribution with
unbounded support. The proposed data augmentation gives that update
a simple probabilistic interpretation. Marginal counts are viewed
as the sizes of unobserved detection sets; their union size is
generated by hypergeometric sampling; and the remaining population
is the all-zero component of a split Poisson variable. Every
Gibbs step is consequently a draw from a standard distribution,
without requiring numerical truncation or normalization.

The construction is best understood as a synthesis.
Raftery's hierarchy supplies the inferential problem, Poisson
splitting supplies the chicken--egg identity, capture--recapture
supplies the role of the number of distinct observed individuals,
and the multivariate Poisson representation supplies the latent
history interpretation. The new step is to recognize that, with
only the marginal counts observed, the necessary capture--recapture
information can be generated sequentially without reconstructing
individual identities or the complete history table.

The numerical comparisons illustrate that the simplicity of the
proposed sampler can also lead to computational advantages.
Although introducing additional latent variables may reduce mixing
efficiency, the lower computational cost per iteration can compensate
for this reduction. For both data sets examined, the proposed sampler
achieves greater effective sample sizes per unit of CPU time than
direct conditional sampling and discrete slice sampling.
The extent of this computational advantage may depend on the number
of sampling occasions, the population size, and the detection
probability.

The proposed construction also applies when detection probabilities
vary across sampling occasions, for example, due to differences in
survey effort or observing conditions. Suppose that
$Y_j\mid N,\theta_j\sim\Bin(N,\theta_j)$ and that independent
$\Beta(a_j,b_j)$ priors are assigned to $\theta_j$.
Conditional on $(N,y_j)$, the detection set $A_j$ remains a uniformly
selected subset of size $y_j$, so the sequential hypergeometric
update is unchanged. The probability that an individual is never
detected becomes $\prod_{j=1}^k(1-\theta_j)$, yielding
\begin{align}
  N-U\mid\mu,\boldsymbol\theta,\boldsymbol y
  &\sim\Pois\left\{\mu\prod_{j=1}^k(1-\theta_j)\right\},\\
  \theta_j\mid N,y_j
  &\sim\Beta(a_j+y_j,b_j+N-y_j).
\end{align}
The proposed augmentation therefore extends directly to heterogeneous
detection probabilities without introducing any nonstandard full
conditional distributions.

More broadly, the proposed sampler illustrates how exploiting
the probabilistic structure of a model can eliminate a seemingly
unavoidable numerical step in posterior computation.
Data augmentation does not resolve the inherent difficulty of
jointly estimating population size and detection probabilities,
but it can provide a simpler and computationally efficient means
of carrying out the resulting posterior inference.

\if1\anon
\section*{Acknowledgments}
The corresponding author, H. Tak, gratefully acknowledges partial support from the Brainpool Fellowship Program 2026–27 of the National Research Foundation in South Korea (RS-2026-25551883).
\fi

\section*{Disclosure of Generative AI Use}
The authors used ChatGPT (GPT-6.2 Sol, OpenAI) for language
refinement and assistance with the organization and presentation
of the manuscript and preparation of the computational code.
All AI-assisted content and code were reviewed and revised by
the authors, who take full responsibility for the manuscript.

\section*{Data Availability Statement}
The two data sets used in the numerical examples are publicly
available in Section 4 of \citet{raftery1988} and are reproduced
in Section~\ref{sec:numerical_examples} of this article.

\section*{Supplementary material}
The R script used to implement the algorithms in the numerical study is available as a supplementary material.

\bibliography{reference}

\end{document}